\documentclass[aps,prd,twocolumn,floatfix,nofootinbib,superscriptaddress]{revtex4-2}

\usepackage{amsmath,amssymb}
\usepackage{graphicx}
\usepackage{xcolor}
\usepackage[colorlinks=true,linkcolor=blue!60!black,citecolor=blue!60!black,urlcolor=blue!60!black]{hyperref}

\makeatletter
\renewcommand{\p@subsection}{}      
\renewcommand{\p@subsubsection}{}
\makeatother
\usepackage{fontawesome}
\expandafter\def\expandafter\UrlBreaks\expandafter{\UrlBreaks\do\-}  

\graphicspath{{figures/}}

\newcommand{\feh}{\ensuremath{[\mathrm{M/H}]}}
\newcommand{\Msun}{\ensuremath{M_\odot}}
\newcommand{\Pdet}{\ensuremath{P_\mathrm{det}}}
\newcommand{\mmax}{\ensuremath{m_\mathrm{max}}}
\newcommand{\mmin}{\ensuremath{m_\mathrm{min}}}
\newcommand{\mpi}{\ensuremath{m_\mathrm{PI}}}
\newcommand{\flowZ}{\ensuremath{f_{\mathrm{low}\text{-}Z}}}  

\begin{document}

\title{From stellar winds to pair instability: the metallicity-dependent maximum black-hole mass from Gaia DR4 and DR5}

\author{Sara Gholamhoseinian}
\email{sg65657@my.utexas.edu}
\affiliation{\mbox{Center for Gravitational Physics, University of Texas at Austin, Austin, TX 78712, USA}}
\author{Digvijay Wadekar}
\affiliation{\mbox{Center for Gravitational Physics, University of Texas at Austin, Austin, TX 78712, USA}}

\date{\today}

\begin{abstract}
Gaia astrometry reveals dormant black holes (BHs) in binaries, and the spectra of their luminous
companions give the metallicity of each system. Gaia BHs can therefore measure how the maximum BH mass
$\mmax$ changes with metallicity, between the wind-dominated regime near solar metallicity and the
pair-instability limit at low metallicity. We build a model of the BH
mass distribution motivated by population-synthesis models, and fit it in a hierarchical Bayesian analysis that accounts for the Gaia selection. Applied to the
Gaia DR4 BHs, the analysis favors a mass function that flattens toward low metallicity (Bayes
factor ${\sim}14$ against a metallicity-independent power-law index) and places the onset of pair instability above
$\sim 36\,\Msun$, without yet bounding it from above. The heaviest DR4 BHs already exceed
$30\,\Msun$, which disfavors wind prescriptions that keep BHs below this mass at all metallicities.
Using mock catalogs, we forecast that the ${\sim}45$ BHs expected in DR5 will measure $\mmax$ at
solar metallicity to within $\pm2\,\Msun$ and its slope toward low metallicity to 20--30\%, a
precision sufficient to discriminate between commonly used wind prescriptions. Furthermore, an optimistic scenario with
${\sim}100$ DR5 BHs can locate the onset of pair instability to within $\pm4\,\Msun$, comparable to
leading constraints from gravitational-wave observations.
\href{https://github.com/saraghl/GaiaBH-max-mass.git}{\faGithub}
\end{abstract}

\maketitle

\section{Introduction}\label{sec:intro}

Black holes (BHs) formed through the collapse of massive stars span a wide range of masses, as
measured in X-ray binaries~\cite{Ozel:2010su,Farr:2010tu,Corral-Santana:2015fud}, in detached
binaries~\cite{Shenar:2022tmt}, through microlensing~\cite{OGLE:2022gdj} and in merging binary
BHs~\cite{KAGRA:2021duu}, but the upper end of this range remains poorly understood. The heaviest BH that stars of a given
metallicity can form, which we refer to as the maximum BH mass, is set by a combination of
stellar winds, the supernova mechanism and pair instability. The winds of hot, massive stars are
driven by radiation pressure on metal lines and become weaker toward low metallicity
(e.g.,~\cite{Vink2001,Sander:2020amn}), allowing metal-poor stars to retain more of their mass and form heavier
BHs (e.g.,~\cite{Mapelli:2009bs,Belczynski:2009xy,Mapelli:2012vf,Spera:2015vkd,SperaMapelli2017,Vink:2020nak,Mapelli:2026ddy}). The supernova mechanism determines how much of the star
falls back onto the newly formed BH and can change its mass by several solar
masses~\cite{Heger:2002by,Fryer2012}. At the highest masses, stars with helium cores of about
30--$65\,\Msun$ become unstable to electron--positron pair production~\cite{Fowler:1964zz,Barkat:1967zz} and lose mass through
strong pulsations~\cite{Woosley:2016hmi,Renzo:2020lwl}, while heavier helium cores are disrupted entirely and leave no
remnant~\cite{Heger:2001cd,Woosley2019,Marchant2019,Farmer:2019jed}. This is expected to produce a gap in the
BH mass spectrum~\cite{Belczynski:2016jno,Stevenson:2019rcw,Woosley:2021xba} with a lower edge near $45\,\Msun$, whose location varies by only about
$3\,\Msun$ with metallicity but shifts between about 40 and $56\,\Msun$ within the $1\sigma$
uncertainty of the ${}^{12}\mathrm{C}(\alpha,\gamma)^{16}\mathrm{O}$
rate~\cite{deBoer:2017ldl,Farmer:2019jed}. The edge also depends on the treatment of convection,
rotation and the hydrogen envelope~\cite{Renzo:2020rzx,Marchant:2020haw,Costa:2020xbc,Vink:2020nak,Winch:2024xdt}
and on possible physics beyond the Standard Model~\cite{Croon:2020oga}. Taken together, these processes predict that the maximum BH mass
rises toward low metallicity until it reaches a ceiling set by pair instability
(e.g.,~\cite{Mapelli:2020vfa}).

Gravitational-wave (GW) observations of merging binary BHs probe this mass
range~\cite{Fishbach:2017zga,KAGRA:2021duu,Callister:2023tgi,LIGOScientific:2025pvj}. Using the
fourth GW transient catalog (GWTC-4.0)~\cite{GWTC4}, Ref.~\cite{Ant25_PISN} found evidence for a
pair-instability gap with a lower edge at $44.3^{+5.9}_{-3.5}\,\Msun$ (see also
Refs.~\cite{Wang:2022gnx,Li:2023yyt,Wang:2025nhf,Ton25_PISN}), and the population
analysis of GWTC-5.0~\cite{GWTC5,GWTC5pop} finds that the distribution of secondary masses
steepens above about $40\,\Msun$, although flexible models do not resolve a sharp
gap~\cite{RayKalogera2026,GWTC5pop}. The heaviest merging BHs complete only a few cycles in the
detector band, so their masses are poorly measured~\cite{GW190521,LIGOScientific:2020ufj,GW231123}, and BHs formed in
earlier mergers or grown by accretion can populate the gap and blur its
edge~\cite{Antonini:2018auk,hierarchical_mergers_agn_kocsis2019,Rod22_Cluster_Monte_Carlo_CMC,umg_hierarchical_must_have_BHspin_Gerosa2021,VanSon20_UMG_Pollution}.
GW observations constrain the metallicity dependence of the
maximum BH mass only indirectly, however. Most mergers cannot be associated with a host galaxy,
so the metallicity of their progenitors must be inferred statistically from models of cosmic
star formation and chemical evolution (e.g.,~\cite{Belczynski:2016obo,Neijssel:2019irh,vanSon:2021zpk,Srinivasan2023,Vijaykumar2024}). Merging BHs
are also only part of the BH population, and massive BHs may become increasingly unlikely to
merge toward low metallicity while those in detached binaries remain
abundant~\cite{ChenGallegos2026}.

Astrometric binaries discovered by Gaia~\cite{GaiaMission,ElBadry2024Review}, long predicted to
include many dormant BHs~\cite{Mashian:2017kyp,Breivik:2017cmy,Yamaguchi:2017nsk,Yalinewich:2018rxd,Wiktorowicz:2020dvb,Chawla2022},
provide BHs for which both quantities can be measured~\cite{Kinugawa:2018akm}. Gaia measures the orbit of a luminous star around an unseen companion, which
gives the mass of the companion, and the spectrum of the luminous star gives the metallicity of
the system. If both stars formed in the same environment, as expected both for isolated binaries
and for binaries assembled dynamically within their birth
cluster~\cite{Chawla2022,Rastello:2023fkx,Tanikawa:2023svu,DiCarlo2024,Tanikawa:2026aop}, this metallicity also traces
that of the BH progenitor. The third data release (DR3)~\cite{GaiaDR3,Gaia:2022nor,Halbwachs2023,Holl2023} revealed
Gaia BH1 and BH2, two BHs of about $9\,\Msun$ around near-solar-metallicity
stars~\cite{ElBadry2023BH1,Chakrabarti:2022eyq,ElBadry2023BH2}. Searches of the
DR3 orbits identified further candidates with massive dark
companions~\cite{Andrews:2022uky,Shahaf:2022smm,Tanikawa:2022xel}, although radial-velocity
follow-up of a sample of such candidates confirmed no new BHs~\cite{Simon:2026tci}. Pre-release DR4 astrometry revealed Gaia BH3, a
$33\,\Msun$ BH around a very metal-poor giant~\cite{GaiaBH3}. The fourth data release (DR4),
based on 66 months of observations~\cite{GaiaDR4}, has now increased the number of
high-confidence BH binaries to 26~\cite{GaiaDR4BH}. Their masses range from about 6 to
$37\,\Msun$, and the two heaviest, Gaia BH3 and the $37\,\Msun$ Gaia BH15, both orbit metal-poor
stars~\cite{Wagg:2026roo}. Unlike GW masses, these masses are measured to a few percent even for the heaviest
BHs~\cite{GaiaBH3,GaiaDR4BH}. The final data release (DR5), based on about 10.5 years of observations, is expected to
detect about 45 BHs under similar cuts~\cite{Nagarajan2025} (see
Refs.~\cite{Shikauchi:2021cij,Chawla2022,Chawla2026} for other forecasts), and dynamical models predict that
a substantial fraction of them may orbit metal-poor stars~\cite{MarinPina2026}.

Turning such a sample into a measurement of the maximum BH mass requires a statistical framework
that accounts for the Gaia selection, which favors nearby, bright systems whose orbits are well
sampled and is harder to model than that of GW detectors. Hierarchical Bayesian inference accounts for selection effects and measurement
uncertainties~\cite{Loredo:2004nn,Mandel2019,Thrane:2018qnx,Vitale:2020aaz} and has recently been applied to Gaia astrometric
binaries~\cite{Yamaguchi2026} and to the DR4 BHs, whose mass distribution was compared with
that of GW BHs~\cite{Vijaykumar:2026zpp,Shariat:2026mrz}, building on forward models~\cite{ElBadry2024} and analytic
approximations~\cite{Lam2025} of the Gaia selection. In this work, we build a model of the BH mass
distribution in which the maximum BH mass rises toward low metallicity up to a pair-instability
limit, calibrate it to the population-synthesis code \texttt{COSMIC}~\cite{Breivik2020}, and fit it
to the Gaia DR4 BHs. Using mock catalogs, we then forecast what DR5 will measure, and we compare
both with the predictions of different prescriptions for winds, supernovae and pair instability.
Section~\ref{sec:method} describes the model and the inference, Sec.~\ref{sec:dr4} the analysis of
DR4, Sec.~\ref{sec:dr5} the DR5 forecast, and Sec.~\ref{sec:physics} the implications for
massive-star physics. We discuss our assumptions in Sec.~\ref{sec:discussion} and conclude in
Sec.~\ref{sec:conclusions}.

\section{Model and inference}\label{sec:method}

\subsection{Population model}\label{sec:model}

We describe the masses $m$ of BHs formed at metallicity \feh\ by a power law that rises smoothly
at low masses and is truncated at a maximum BH mass that depends on metallicity, similar to
models of the GW population~\cite{Fishbach:2017zga,TalbotThrane2018,KAGRA:2021duu},
\begin{align}
p(m \mid \feh, \Lambda) &\propto m^{-\alpha(\feh)}\, S(m;\mmin,\delta_m) \nonumber\\
&\quad\times \Theta\!\left[\mmax(\feh) - m\right], \label{eq:pop}\\
\mmax(\feh) &= \left[L(\feh)^{-n} + \mpi^{-n}\right]^{-1/n}, \label{eq:edge}\\
L(\feh) &= m_0 + \beta\,\feh, \label{eq:line}\\
\alpha(\feh) &= \alpha + \alpha_1\,\feh, \label{eq:alpha}
\end{align}
where $\Theta$ is the Heaviside step function and $\Lambda = (\alpha, \alpha_1, m_0, \beta, \mpi)$
are the population parameters. $L$ describes the linear dependence of the maximum BH mass with metallicity: $m_0$ is its value at solar metallicity and $\beta < 0$ its change per dex. The ceiling $\mpi$ marks the lower edge of the
pair-instability gap, where the maximum BH mass stops rising because pair
instability removes the heaviest progenitors. The maximum BH mass therefore follows $L$ at high metallicity, where $L \ll \mpi$, and approaches $\mpi$ at low
metallicity, where $L \gg \mpi$. The exponent $n$ sets how sharply the line joins the ceiling, and we fix $n = 40$, for which the maximum BH mass lies only 1.7\% below $\mpi$ at the metallicity where the two meet.
The power-law index $\alpha(\feh)$ sets the relative numbers of light and heavy BHs at each
metallicity. We let it vary linearly with metallicity because \texttt{COSMIC}
(Sec.~\ref{sec:popsynth}) and the DR4 BHs (Sec.~\ref{sec:dr4}) both prefer it (see also Ref.~\cite{Chawla2022}): $\alpha_1 > 0$
means that the mass function flattens toward low metallicity, so that a larger fraction of the BHs
lie near the maximum BH mass. In the limit of metal-free (Population~III) stars, population models
likewise predict BHs that are typically heavier than those of metal-enriched
stars~\cite{Kinugawa:2014zha,Hartwig:2016nde,Belczynski:2016ieo,Liu:2020ufc,Tanikawa:2020cca}. Following Ref.~\cite{TalbotThrane2018}, the smoothing function $S$
rises from zero at the minimum BH mass $\mmin$ to unity at $\mmin + \delta_m$,
\begin{equation}
S(m;\mmin,\delta_m) =
\begin{cases}
0, & m' < 0, \\[2pt]
\left[1 + e^{f(m')}\right]^{-1}, & 0 \le m' < \delta_m, \\[2pt]
1, & m' \ge \delta_m,
\end{cases}
\label{eq:smoothing}
\end{equation}
with $m' = m - \mmin$ and $f(m') = \delta_m/m' + \delta_m/(m' - \delta_m)$. The low-mass end is set
by the supernova mechanism~\cite{Shui:2026vgk,Olejak:2026ign} rather than by the maximum BH mass, so we fix $\mmin$ and $\delta_m$
at the values of Sec.~\ref{sec:popsynth}. We normalize $p(m \mid \feh, \Lambda)$ to unity at each
metallicity, so that the model describes how BH masses are distributed at a given metallicity but
not how many BHs form there. We restrict the analysis to $\feh \le 0$. Above solar metallicity the
maximum BH mass of \texttt{COSMIC} stops falling and stays near $9\,\Msun$, which the line cannot
follow.

\subsection{Reference population from \texttt{COSMIC}}\label{sec:popsynth}

We calibrate the model to the BHs formed in \texttt{COSMIC} v4.3.2~\cite{Breivik2020}, which
evolves stars with the analytic formulae of \texttt{SSE}~\cite{Hurley2000} and binaries with
those of \texttt{BSE}~\cite{Hurley2002}. We evolve every BH
progenitor as a single star, so that its BH mass is set by its initial mass and metallicity
alone. We discuss the effect of binary interactions in Sec.~\ref{sec:disc-binary}. Our reference prescriptions are the default settings of
\texttt{COSMIC}: the metallicity-dependent winds of Ref.~\cite{Vink2001} with enhanced mass loss
for luminous blue variables~\cite{Belczynski:2009xy} (\texttt{windflag}~$=3$), pair instability fitted to the models of
Ref.~\cite{Marchant2019} (\texttt{pisn}~$=-2$), and the rapid supernova prescription of
Ref.~\cite{Fryer2012} (\texttt{remnantflag}~$=3$), which is also used by the dynamical population
behind the predicted numbers of Gaia BHs~\cite{DiCarlo2024,Nagarajan2025}. We draw 20{,}000
initial masses from the initial mass function of Ref.~\cite{Kroupa2001} between 15 and
$150\,\Msun$, near the observed upper mass limit of stars~\cite{Figer2005}, each with the metallicity of a star drawn at random from our host pool
(Sec.~\ref{sec:selection}) within the range of validity of \texttt{SSE},
$-2.15 \le \feh \le +0.33$~\cite{Hurley2000}. Here $\feh = \log_{10}(Z/Z_\odot)$ with
$Z_\odot = 0.014$~\cite{Asplund2009}. Below $\feh \approx -1.4$, the maximum BH mass is set by
pair instability, while for $-1.3 \lesssim \feh \lesssim -0.2$ the heaviest BHs form from
progenitors at the upper mass limit, so that the maximum BH mass there depends on this limit and
on the extrapolated evolution of the most massive stars.

We fit Eq.~\eqref{eq:pop} to the 10{,}655 simulated BHs at $\feh < 0$, with exact masses and no
selection, setting $\mmin$ to the lightest BH mass minus $\delta_m = 0.5\,\Msun$. Table~\ref{tab:truth}
lists the best-fitting values, which we adopt as the reference population. The fit strongly
prefers a metallicity-dependent power-law index over a constant one, with $\Delta\ln Z = 37.6$ and $\alpha_1 = 0.84$. The reference maximum BH mass lies within $1.5\,\Msun$ of the maximum BH mass
of \texttt{COSMIC} at all $\feh \le 0$ and slightly above it, since every simulated BH must lie
below the maximum BH mass of the model. The line reaches the ceiling at $\feh = -1.23$, and below
$\feh = -1.31$ the maximum BH mass lies within 0.3\% of $\mpi$. Appendix~\ref{app:calibration}
shows the fit against the simulated BHs.

\begin{table}[t]
\caption{Reference values of the population parameters, from the fit of Eq.~\eqref{eq:pop} to
the 10{,}655 BHs at $\feh < 0$ of our \texttt{COSMIC} simulation with the reference
prescriptions. The fixed parameters are $\mmin = 5.20\,\Msun$, $\delta_m = 0.5\,\Msun$ and
$n = 40$.}
\label{tab:truth}
\begin{ruledtabular}
\begin{tabular}{ccccc}
$\alpha$ & $\alpha_1$ & $m_0\,[\Msun]$ & $\beta\,[\Msun\,\mathrm{dex}^{-1}]$ & $\mpi\,[\Msun]$ \\
\colrule
1.33 & 0.84 & 9.17 & $-28.08$ & 43.69 \\
\end{tabular}
\end{ruledtabular}
\end{table}

To relate the maximum BH mass to stellar physics, we also compute it for the other prescriptions
for winds, remnant masses and pair instability that \texttt{COSMIC} provides, changing one
setting at a time. We evolve a grid of 200 initial masses between 15 and $150\,\Msun$ at each of
50 metallicities and take the heaviest BH at each metallicity. Appendix~\ref{app:cosmic} lists the
prescriptions and their maximum BH masses.

\begin{figure*}[t]
\centering
\includegraphics[width=\linewidth]{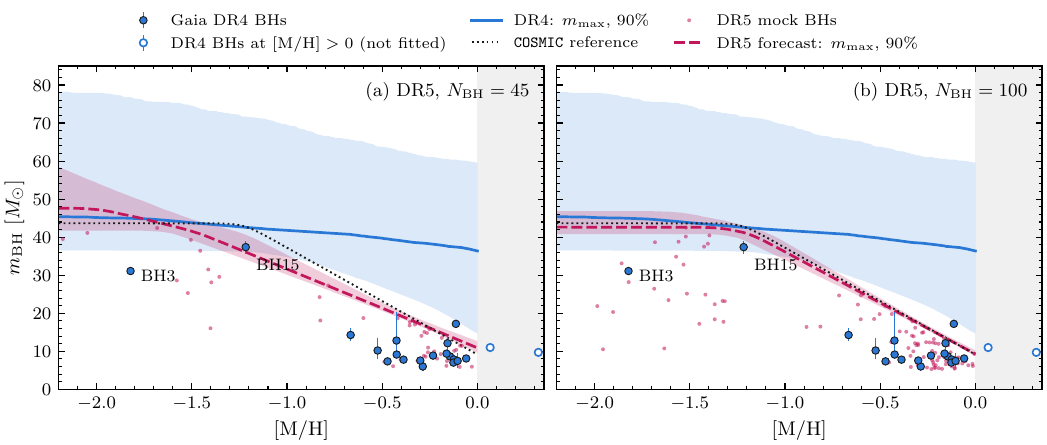}
\caption{Maximum BH mass as a function of host metallicity, inferred from the Gaia DR4 BHs and our
forecast for DR5. Blue points: the 19 DR4 BHs that we fit~\cite{GaiaDR4BH}, and the median (line) and central 90\% interval (band) of the maximum BH mass inferred
from them. Pink: a representative mock DR5 catalog with $N_\mathrm{BH} = 45$ (a) and 100 (b), in the
optimistic scenario with 20\% of the detected hosts below $\feh = -1.31$; pink points are its BHs, and
the dashed line and band the maximum BH mass inferred from them. Black dotted line: the
reference maximum BH mass, from which the mock catalogs are drawn. DR4 bounds the maximum BH mass
from below at low metallicity, through BH3 and BH15, but constrains it only loosely near solar
metallicity. However, DR5 has the potential to trace the maximum BH mass across the full metallicity range.}
\label{fig:dr4-mmax}
\end{figure*}

\subsection{Host stars and Gaia selection}\label{sec:selection}

The hosts of our mock BHs are real Gaia DR3 stars with metallicities derived from their XP
spectra~\cite{Andrae2023} and masses from the FLAME module~\cite{Creevey2023}. The resulting pool
contains 287{,}220 stars with $\feh \le 0$, of which only 0.9\% lie below $\feh = -1.31$, where
the reference maximum BH mass reaches the ceiling. We draw orbital periods
log-uniformly between 100 and 4400~days, the period of Gaia BH3 and the longest among the DR4
BHs~\cite{GaiaDR4BH}, eccentricities uniformly between 0 and 0.9, and isotropic orientations.

We model the selection with the analytic approach of Ref.~\cite{Lam2025}. For each host star and
BH mass, the detection probability $\Pdet(m \mid \mathrm{star})$ is the fraction of all orbits
that pass a set of detection cuts, with uncertainties that scale as the inverse square root of the
observing time, 66~months in DR4 and 126~months in DR5. For the DR4 fit, we use the cuts of the
DR4 BH search~\cite{GaiaDR4BH}: a parallax signal-to-noise ratio $\varpi/\sigma_\varpi > 7$, an
astrometric mass function $m^3/(m + M_\star)^2$ above $2\,\Msun$, and a companion more than twice
as massive as its host. We combine them with the conditions for Gaia to fit an orbit: the
semi-major axis $a_0$ of the stellar orbit measured with a signal-to-noise ratio above 5, a
predicted renormalized unit weight error (RUWE) above 1.4, and a period below
4400~days~\cite{Nagarajan2025}. For the DR5 forecast, we use the cuts of
Ref.~\cite{Nagarajan2025}, which also underlie the predicted number of DR5 BHs: the same orbit
conditions and $\varpi/\sigma_\varpi > 5$. The DR4 fit is identical with either set of cuts
(Appendix~\ref{app:inference}, which also gives the equations and the calculation).

\subsection{Hierarchical inference}\label{sec:inference}

Each detected BH $i$ provides $K = 500$ samples $m_{ik}$ of its mass posterior, drawn under a
prior $\pi(m) \propto 1/m$, and the metallicity $\feh_i$ of its host, which we treat as exact.
For the mock catalogs, whose hosts are drawn from the pool, the likelihood
is~\cite{Mandel2019}
\begin{equation}
\mathcal{L}(\Lambda) \propto \frac{1}{\varepsilon(\Lambda)^{N}}\prod_{i=1}^{N}
\frac{1}{K}\sum_{k=1}^{K}\frac{p(m_{ik} \mid \feh_i, \Lambda)}{\pi(m_{ik})},
\label{eq:like}
\end{equation}
where
\begin{equation}
\varepsilon(\Lambda) = \frac{1}{N_\star}\sum_{j=1}^{N_\star}\int p(m \mid \feh_j, \Lambda)\,
\Pdet(m \mid \mathrm{star}\ j)\,dm
\label{eq:eps}
\end{equation}
is the fraction of the population that Gaia would detect, with the sum running over all
$N_\star$ stars of the pool. This form assumes that every star of the pool is equally likely to
host a BH. The DR4 hosts are not consistent with this assumption, since 2 of the 19 lie below
$\feh = -1$ against 1.3\% predicted (Sec.~\ref{sec:dr4-sample}). For DR4, we therefore condition on
the observed hosts and normalize each BH by its own detection probability,
\begin{equation}
\mathcal{L}(\Lambda) \propto \prod_{i=1}^{N}
\frac{K^{-1}\sum_{k} p(m_{ik} \mid \feh_i, \Lambda)/\pi(m_{ik})}
{\int p(m \mid \feh_i, \Lambda)\,\Pdet(m \mid \mathrm{star}\ i)\,dm}.
\label{eq:like-host}
\end{equation}
This likelihood does not depend on how BH hosts are distributed in metallicity, at the price of
ignoring the information in the host distribution. Appendix~\ref{app:inference} derives both
forms.

Table~\ref{tab:priors} lists the priors. We restrict $\beta \le 0$, so that the maximum BH mass
never falls toward low metallicity, as in every \texttt{COSMIC} prescription
(Appendix~\ref{app:cosmic}). The flat prior on $\mpi$ between 30 and $100\,\Msun$ covers the
predicted lower edge of the pair-instability gap, about 40--$56\,\Msun$~\cite{Farmer:2019jed},
and the pair-instability prescriptions of \texttt{COSMIC}, about 44--$61\,\Msun$, with a wide
margin. We sample the value of the line at the mean metallicity of the catalog rather than $m_0$,
since the two are less correlated, and sample the posterior with the nested
sampling~\cite{Skilling:2006gxv} code \texttt{dynesty}~\cite{Speagle2020}. We summarize each posterior by its median and central 90\%
credible interval, and we quantify the precision of a parameter by $\sigma_{90}$, half the width
of this interval.

\begin{table}[t]
\caption{Priors on the population parameters. $\mathcal{U}(a, b)$ denotes a flat prior between
$a$ and $b$. $m_{0,\mathrm{c}}$ is the value of the line at the mean metallicity of the catalog,
which we sample in place of $m_0$.}
\label{tab:priors}
\begin{ruledtabular}
\begin{tabular}{lll}
Parameter & Description & Prior \\
\colrule
$\alpha$ & Power-law index at $\feh = 0$ & $\mathcal{U}(-2, 8)$ \\
$\alpha_1$ & Slope of $\alpha$ with \feh & $\mathcal{U}(-5, 5)$ \\
$m_{0,\mathrm{c}}\,[\Msun]$ & $L$ at catalog mean \feh & $\mathcal{U}(5, 100)$ \\
$\beta\,[\Msun\,\mathrm{dex}^{-1}]$ & Slope of $L$ & $\mathcal{U}(-60, 0)$ \\
$\mpi\,[\Msun]$ & Onset of pair instability & $\mathcal{U}(30, 100)$ \\
\end{tabular}
\end{ruledtabular}
\end{table}

\section{Gaia DR4}\label{sec:dr4}

\subsection{Sample}\label{sec:dr4-sample}

Of the 26 high-confidence BHs of DR4~\cite{GaiaDR4BH}, we fit the 19 that fall within the
population and selection that we model: astrometric orbits with periods between 100 and
4400~days around normal stars with $\feh \le 0$. Appendix~\ref{app:dr4-sample} lists the sample
and the reasons for each exclusion. Figure~\ref{fig:dr4-mmax} also shows BH8 and BH14 (open
circles), whose hosts lie above solar metallicity, outside the fitted range (grey region). We take the metallicities from the XP spectra~\cite{Andrae2023},
as for our host pool, and represent each BH mass by samples from a split log-normal distribution
matching the asymmetric uncertainties of Ref.~\cite{GaiaDR4BH}. Two of the 19 hosts, those of
BH3 ($\feh = -1.82$) and BH15 ($-1.22$), lie below $\feh = -1$. If every star of our pool were
equally likely to host a BH, only 1.3\% of the detected hosts would lie there, so the DR4 sample
supports the suggestion that BH companions are overrepresented at low
metallicity~\cite{ElBadry2024BH3,MarinPina2026,Chawla2026,Chawla:2026edr,Mouzykantskii:2026pkd}.

\subsection{Results}\label{sec:dr4-results}

Figure~\ref{fig:dr4-mmax} shows the maximum BH mass inferred from the 19 DR4 BHs. The data prefer
a mass function that flattens toward low metallicity, with
$\alpha_1 = 3.3^{+1.5}_{-2.1}$ and $\alpha_1 > 0$ in more than 99\% of the posterior. The power-law index
is $\alpha = 3.7^{+1.2}_{-1.3}$ at solar metallicity, where most DR4 BHs have masses of
7--$13\,\Msun$, and $-1.2^{+2.3}_{-2.0}$ at $\feh = -1.5$, where the two heaviest BHs lie. The
Bayes factor in favor of a metallicity-dependent index over a constant one is about 14
($\Delta\ln Z = 2.65$). This preference rests on BH3 and BH15. Without either one, the Bayes
factor drops to about 3, and without both, the data no longer constrain $\alpha_1$. Fitting the
same BHs with the stricter DR3 cuts gives the same result (Appendix~\ref{app:inference}).

The onset of pair instability lies above $36.5\,\Msun$ at 95\% confidence, with a median of
$46\,\Msun$, because the maximum BH mass must exceed the $37.4\,\Msun$ of BH15 at its metallicity.
The DR4 data do not bound $\mpi$ from above: its 95th percentile, $92\,\Msun$, lies close to the
upper end of the prior. The maximum BH mass at solar metallicity is also weakly constrained,
$36^{+23}_{-22}\,\Msun$. With a steep mass function near solar metallicity, a maximum BH mass well
above the heaviest observed BH remains consistent with the data, so DR4 constrains the shape of
the mass function better than its upper edge.

One DR4 BH stands out against the reference \texttt{COSMIC} population. Gaia BH18 has a mass of
$17.2^{+0.7}_{-0.7}\,\Msun$~\cite{GaiaDR4BH} and a host with $\feh = -0.11$ from the XP
spectrum~\cite{Andrae2023}, or $+0.03$ in the DR4 catalog~\cite{GaiaDR4BH}, whereas the maximum BH
mass of the reference \texttt{COSMIC} model is $11.3\,\Msun$ at $\feh = -0.11$ and $8.7\,\Msun$ at
solar metallicity.
Among the \texttt{COSMIC} prescriptions, only the winds of Ref.~\cite{Hurley2000} and the weak
winds discussed in Sec.~\ref{sec:physics} form a BH this heavy at this metallicity. Alternatively,
binary evolution may have made the BH heavier than single-star evolution would
(Sec.~\ref{sec:disc-binary}), or the host may be more metal-poor than measured: the reference
model reaches $17\,\Msun$ only at $\feh \approx -0.3$, which would require an error larger than
the typical XP uncertainty of 0.1--0.3~dex~\cite{Andrae2023}, and in the direction opposite to
the DR4 catalog value.

\section{Forecast for DR5}\label{sec:dr5}

\subsection{Mock catalogs}\label{sec:catalogs}

\begin{figure*}[t]
\centering
\includegraphics[width=\linewidth]{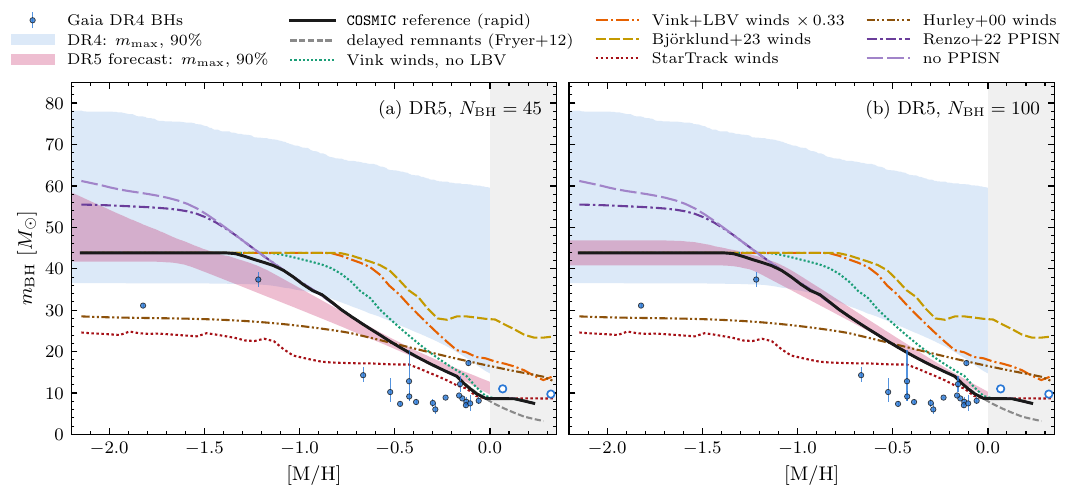}
\caption{Similar to Fig.~\ref{fig:dr4-mmax}, but including the maximum BH mass of \texttt{COSMIC} single stars for prescriptions that each change one setting of
the reference model (black). The winds of
Ref.~\cite{Hurley2000} and of \texttt{StarTrack} already fall below BH3 and BH15 in DR4. The DR5 bands are
centered on the reference model by design, but their widths show that upcoming data could potentially distinguish various wind and pair-instability prescriptions.}
\label{fig:cosmic}
\end{figure*}

To forecast DR5, we draw mock catalogs from the reference population. For each binary, we draw a
host star from the pool, a BH mass from Eq.~\eqref{eq:pop} at the metallicity of the host, and an
orbit, and we keep the binary if it passes the DR5 cuts, until the catalog contains $N$ BHs. We
assign every BH a fractional mass uncertainty of 3\%, comparable to those of Gaia
BH1--BH3~\cite{ElBadry2023BH1,ElBadry2023BH2,GaiaBH3}, and represent it by 500 posterior samples.
Since the DR4 hosts are more metal-poor than our pool, we consider scenarios in which a fraction
$\flowZ$ of the detected hosts lies below $\feh = -1.31$, where the reference maximum
BH mass reaches the ceiling. We obtain them by thinning the metal-rich part of the pool. Besides
the unaltered pool, for which $\flowZ \approx 0.5\%$, we consider
$\flowZ = 10$, 20, 30 and 50\%. In DR4, 1 of the 19 hosts lies below $\feh = -1.31$ and
2 below $\feh = -1$, between the unaltered pool and $\flowZ = 10\%$; we refer to
$\flowZ = 20\%$ as the optimistic scenario. For each scenario, we build four catalogs
at each of $N = 30$, 45, 100 and 300, where 45 is the number of BHs expected in
DR5~\cite{Nagarajan2025} and 100 an optimistic case, and we fit them with
Eq.~\eqref{eq:like}. Figures~\ref{fig:dr4-mmax}--\ref{fig:cosmic} show, at each $N$, the catalog
whose precision on $\mpi$ is the median of the four.

\subsection{Results}\label{sec:dr5-results}

\begin{table}[t]
\caption{Forecast precision $\sigma_{90}$ (half-width of the 90\% interval) for DR5, the median
over four mock catalogs, for the unaltered host pool ($\flowZ \approx 0.5\%$) and the
optimistic scenario ($\flowZ = 20\%$). $\mmax(0)$ and $\mmax(-1)$ are the maximum BH mass
at $\feh = 0$ and $-1$, in \Msun; $\beta$ is in $\Msun\,\mathrm{dex}^{-1}$. The reference values
are $\mmax(0) = 9.2\,\Msun$, $\mmax(-1) = 37.3\,\Msun$, $\beta = -28.1\,\Msun\,\mathrm{dex}^{-1}$,
$\alpha_1 = 0.84$ and $\mpi = 43.7\,\Msun$. A flat prior on $\mpi$ alone gives
$\sigma_{90} = 31.5\,\Msun$.}
\label{tab:forecast}
\begin{ruledtabular}
\begin{tabular}{lrrrrrr}
Scenario & $N$ & $\mmax(0)$ & $\mmax(-1)$ & $\beta$ & $\alpha_1$ & $\mpi$ \\
\colrule
$\flowZ \approx 0.5\%$ & 30 & 3.2 & 7.8 & 10.6 & 3.6 & 31.8 \\
 & 45 & 1.5 & 6.7 & 8.1 & 3.0 & 31.8 \\
 & 100 & 0.7 & 3.0 & 3.1 & 1.7 & 30.5 \\
 & 300 & 0.4 & 1.7 & 2.0 & 1.2 & 29.3 \\
\colrule
$\flowZ = 20\%$ & 30 & 5.2 & 4.8 & 9.4 & 1.5 & 27.8 \\
 & 45 & 1.6 & 4.0 & 5.9 & 1.4 & 26.6 \\
 & 100 & 1.1 & 3.8 & 6.9 & 0.8 & 3.5 \\
 & 300 & 0.4 & 1.7 & 1.9 & 0.4 & 1.6 \\
\end{tabular}
\end{ruledtabular}
\end{table}

\begin{figure}[t]
\centering
\includegraphics[width=\linewidth]{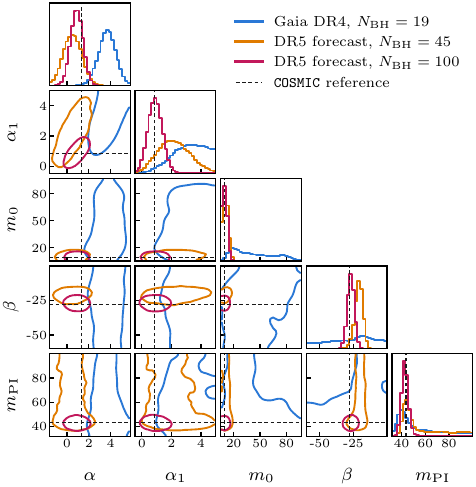}
\caption{Posteriors of the population parameters of Eqs.~\eqref{eq:pop}--\eqref{eq:alpha} from the 19
Gaia DR4 BHs (blue) and our forecast for DR5 with $N_\mathrm{BH} = 45$ (orange) and 100 (red), for
the mock catalogs of Fig.~\ref{fig:dr4-mmax}. Contours enclose 90\% of the posterior. Black dashed
lines show the \texttt{COSMIC} reference values (Table~\ref{tab:truth}), from which the mock DR5 catalogs
are drawn. $\alpha$ is the power-law index of the BH mass function at solar metallicity and
$\alpha_1$ its slope with metallicity; $m_0$ and $\beta$ (in \Msun\ and $\Msun\,\mathrm{dex}^{-1}$)
are the value at solar metallicity and the slope of the line $L$, and $\mpi$ (in \Msun) is the
onset of pair instability. DR4 already bounds $\alpha_1$ away from zero ($\alpha_1 > 0$ in more than
99\% of the posterior; Bayes factor ${\sim}14$ against a metallicity-independent index), i.e., the
BH mass function changes with metallicity.}
\label{fig:corner}
\end{figure}

Table~\ref{tab:forecast} summarizes the forecast. With the 45 BHs expected in DR5, the maximum
BH mass at solar metallicity is measured to $\sigma_{90} \approx 1.5\,\Msun$ in both scenarios,
and the slope $\beta$ of its rise toward low metallicity to 20--30\%. In contrast to DR4, the
heaviest BHs near solar metallicity now lie close to the maximum BH mass, so DR5 measures the upper
edge directly. The maximum BH mass at $\feh = -1$ is measured to 4--$7\,\Msun$, and better when
more hosts are metal-poor. The flattening of the mass function, $\alpha_1$, is measured to
$\sigma_{90} \approx 1.4$ in the optimistic scenario but only to about 3 with the unaltered pool.
At $N = 30$, the precision on $\mmax(0)$ and $\beta$ varies strongly between catalogs, and the
step from 30 to 45 BHs brings the largest gain. Figure~\ref{fig:corner} compares the full posteriors
of DR4 and of the DR5 catalogs of Fig.~\ref{fig:dr4-mmax}.

\begin{figure*}[t]
\centering
\includegraphics[width=\linewidth]{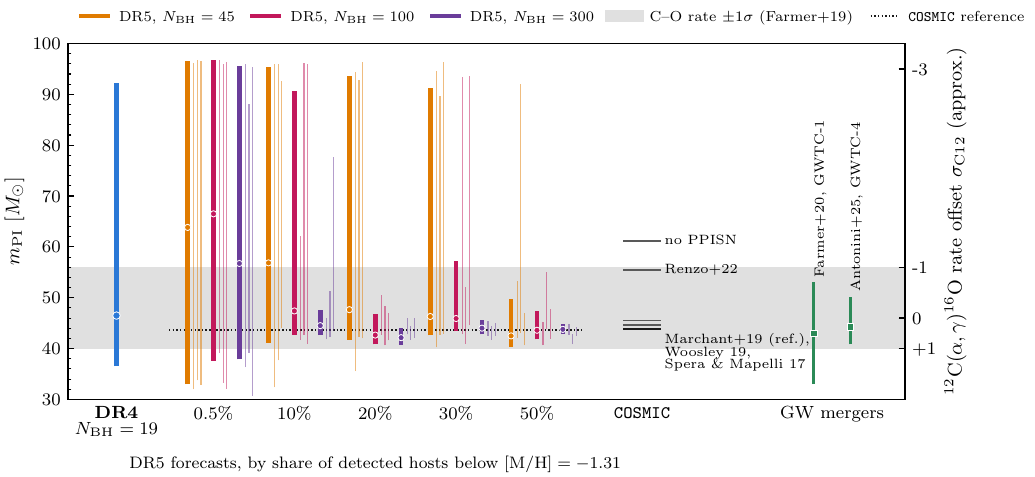}
\caption{Constraints on the lower edge of the pair-instability gap $\mpi$. Left: central 90\% intervals and medians from the 19 Gaia DR4 BHs
(blue) and our forecast for DR5 with $N_\mathrm{BH} = 45$, 100 and 300. We also show different scenarios for the fraction of detected hosts below $\feh = -1.31$; 0.5\% is that of our host pool. We draw four mock catalogs for each scenario and $N_\mathrm{BH}$ (thin bars); the thick bar shows the one with the median precision. DR4 bounds $\mpi$ only
from below. With 20\% of metal-poor hosts, 100 BHs could locate $\mpi$ to
$\sigma_{90} \approx 3.5\,\Msun$. Right: the heaviest BH at $\feh \le 0$ in the \texttt{COSMIC}
pair-instability prescriptions, and the lower edge of the pair-instability gap inferred from the BH
mergers of GWTC-1~\cite{Farmer:2020xne} (90\%) and GWTC-4~\cite{Ant25_PISN}; the latter is the mass
at which the BH spin distribution changes. Grey band and right axis: the edge obtained by
Refs.~\cite{Farmer:2019jed,Farmer:2020xne} for ${}^{12}\mathrm{C}(\alpha,\gamma)^{16}\mathrm{O}$
rates offset by $\sigma_\mathrm{C12}$ from the median rate.}
\label{fig:mpi}
\end{figure*}

The onset of pair instability requires both more BHs and more metal-poor hosts
(Fig.~\ref{fig:mpi}). With the unaltered
pool, the posterior of $\mpi$ remains close to the prior even with 300 BHs, since only a handful of
hosts lie below $\feh = -1.31$. In the optimistic scenario, all four catalogs at $N = 100$
locate $\mpi$ to $\sigma_{90} \approx 3.5\,\Msun$, and at $N = 300$ to $1.6\,\Msun$. The
constraint at $N = 100$ is not guaranteed, however: in the scenarios with 10\% and 30\% of
metal-poor hosts, only one and two of the four catalogs at $N = 100$ bound $\mpi$ from above, while
the others give only a lower bound near 41--$45\,\Msun$. An upper bound requires a BH close to the
ceiling. If half of the hosts are metal-poor, 45 BHs already locate $\mpi$ to about $5\,\Msun$ in three of
the four catalogs. At $N = 300$, the scenarios with $\flowZ \ge 10\%$ locate $\mpi$ to a
median $\sigma_{90}$ of 1--$3.5\,\Msun$.

These forecasts assume that the reference population (motivated from \texttt{COSMIC}) is correct, and the DR4 BHs suggest that it
may not be (Fig.~\ref{fig:corner}). DR4 prefers a steeper mass function at solar metallicity
($\alpha = 3.7^{+1.2}_{-1.3}$, against 1.33 in the reference) and a stronger flattening toward low
metallicity ($\alpha_1 \approx 3$, against 0.84). The first would place fewer BHs near the maximum
BH mass at solar metallicity and weaken the DR5 constraint there, while the second would place more
metal-poor BHs near the maximum BH mass and strengthen the constraints at low metallicity.

\section{Implications for massive-star physics}\label{sec:physics}

Figure~\ref{fig:cosmic} compares the maximum BH masses of the \texttt{COSMIC} prescriptions with
the constraints from DR4 and the forecast for DR5. A prescription can be disfavored in two ways.
If its maximum BH mass lies above the inferred band, it predicts BHs heavier than the data allow.
If it lies below an observed BH, it cannot form that BH at all.

\paragraph*{Winds.} Winds have the largest effect on the maximum BH mass. Two prescriptions,
the winds of Ref.~\cite{Hurley2000} and those of the \texttt{StarTrack} code~\cite{Belczynski2008},
keep the maximum BH mass below 28.5 and $24.8\,\Msun$ at all metallicities. Both are already
excluded by BH3 ($31.1\,\Msun$) and BH15 ($37.4\,\Msun$), unless these BHs did not form from single
stars (Sec.~\ref{sec:disc-hosts}). At the other extreme, weak winds leave heavier BHs near solar
metallicity: the winds of Refs.~\cite{Bjorklund2023,Krticka2024} give a maximum BH mass of about
$28\,\Msun$ at solar metallicity, and the reference winds reduced by a factor of 3 give
$18\,\Msun$. DR4 does not yet constrain them, but with 45 DR5 BHs, all three lie above the
forecast band at $-0.9 \lesssim \feh \le 0$ in each of our mock catalogs, in both the unaltered and
the optimistic scenario. With 100 BHs, the same holds for the winds of Ref.~\cite{Vink2001} without
the enhanced mass loss of luminous blue variables at $-1 \lesssim \feh \lesssim -0.1$ in the
unaltered scenario. DR5 will therefore be precise enough to distinguish winds weaker than those of
Ref.~\cite{Vink2001} from the standard rates; which the data favor is for DR5 to decide, since our reference
population is chosen by hand. The mass of BH18 (Sec.~\ref{sec:dr4-results}) points the other way, and
DR5 will show whether it is an outlier.

\paragraph*{Remnant masses.} The remnant-mass prescriptions change the maximum BH mass only near
solar metallicity, by at most $3\,\Msun$ (Appendix~\ref{app:cosmic}). Near solar metallicity, they all lie within the
DR5 band at $N = 45$, and at $N = 100$ the heaviest of them rise above it only at
$\feh \gtrsim -0.1$. Gaia therefore cannot distinguish the supernova mechanisms encoded in these
prescriptions through the maximum BH mass alone.

\paragraph*{Pair instability.} The pair-instability prescriptions differ only below
$\feh \approx -1.2$, where the maximum BH mass levels off between $44$ and $61\,\Msun$. DR4 and
the DR5 forecast with 45 BHs cannot distinguish them. In the optimistic scenario with 100 BHs,
the DR5 band of every mock catalog separates the reference from the models without pulsational pair instability and those of
Ref.~\cite{Renzo2022} with the parameters of Ref.~\cite{Hendriks2023}, which reach 61 and
$55\,\Msun$, while the prescriptions of Refs.~\cite{SperaMapelli2017,Woosley2019} remain
indistinguishable from it. A precision of $\sigma_{90} \approx 3.5\,\Msun$ on $\mpi$ is
comparable to current GW measurements of the lower edge of the gap,
$44.3^{+5.9}_{-3.5}\,\Msun$~\cite{Ant25_PISN}, and would constrain the
${}^{12}\mathrm{C}(\alpha,\gamma)^{16}\mathrm{O}$ rate~\cite{Farmer:2019jed,Farmer:2020xne,Mehta:2021fgz,Wang:2025nhf}
with BHs whose metallicity is known. The edges that we compare with in Fig.~\ref{fig:mpi}
(right axis) were computed for helium stars at $Z = 10^{-3}$, and winds and metallicity move them
by a few \Msun, so this comparison is approximate. Since Gaia and GW observations reach the gap edge with
different BHs and different systematics, the two could be combined in a joint hierarchical
analysis, we leave this direction to future work.

\section{Discussion}\label{sec:discussion}

\subsection{Form of the population model}\label{sec:disc-line}

Our model assumes that the maximum BH mass rises linearly toward low metallicity up to a sharp
ceiling. In \texttt{COSMIC}, it follows a curve that the model reproduces to within $1.5\,\Msun$
at $\feh \le 0$ (Sec.~\ref{sec:popsynth}), so the model is adequate for the forecast, whose mock
catalogs are drawn from the same model that we fit. The linear index $\alpha(\feh)$ is set mostly by
the metal-rich BHs and gives a flatter mass function below $\feh \approx -0.7$ than \texttt{COSMIC}
does, so the mock catalogs contain more heavy metal-poor BHs than \texttt{COSMIC} predicts
(Appendix~\ref{app:calibration}). The forecasts for $\mpi$ are optimistic to this extent. Other prescriptions, such as the weak winds
of Sec.~\ref{sec:physics}, follow different shapes, and a comparison with them should use the
inferred maximum BH mass where data exist rather than the extrapolated line.

\subsection{Hosts and selection}\label{sec:disc-hosts}

For DR4, we normalize each BH by the detection probability of its own host
[Eq.~\eqref{eq:like-host}], which is robust to how BH hosts are distributed in metallicity but
discards the information in that distribution. The DR5 forecasts instead draw hosts from the pool,
with the metal-poor fraction set by hand. A model in which the occupation fraction of BHs depends
on metallicity~\cite{Chawla2026,Chawla:2026edr} would combine both and could be fitted jointly with the mass distribution.

Our selection is simpler than the processing of real Gaia data. We predict the excess
astrometric noise from the orbit rather than from individual observations, which
Ref.~\cite{Lam2025} found to overestimate it in DR3, and we apply the cuts without measurement
noise. The DR4 BHs were found with a different, more complex pipeline~\cite{GaiaDR4BH}. Since
Gaia detects heavy BHs more easily than light ones, a mismatch between the modeled and the real
selection would bias the inferred mass function. Our fits with and without the cuts of the DR4 BH search, and with the stricter DR3 cuts, agree,
but all use the same analytic model, so this agreement does not test the model itself. In
particular, the model overestimates the detectability of orbits longer than the observing time,
which biases $\alpha$ low (Appendix~\ref{app:pdet}).
We also treat the host metallicities as exact, whereas the XP values have uncertainties of
0.1--0.3~dex~\cite{Andrae2023}; for BH15, the RVS spectrum gives $\feh = -1.62$~\cite{Wagg:2026roo}, against $-1.22$ from XP. This matters most where the maximum BH mass changes steeply with
metallicity, as for BH18.

We describe the maximum BH mass as a function of the metallicity of the host rather than of the
BH progenitor. The two are equal if both stars formed in the same environment, as \texttt{COSMIC}
assumes~\cite{Breivik2020}, and approximately so for binaries assembled in a star cluster. For
example, Gaia BH3 belongs to the ED-2 stream, the remnant of a disrupted cluster with a negligible
spread in metallicity~\cite{Balbinot2024}, and likely formed through dynamical interactions
there~\cite{MarinPina2024}.

Our population contains only BHs formed from single stars, as in isolated binaries and in
dynamically assembled binaries in which a star captures such a BH. In dense clusters, a star can
also pair with a BH formed in an earlier BH or stellar merger, which can lie above the
pair-instability ceiling, as inferred for the GW population~\cite{Ant25_PISN,GWTC5pop}. Since our
model truncates the mass distribution at $\mmax$, a single such BH would bias the inferred ceiling
upward. Hierarchical mergers require the high escape velocities of globular and nuclear
clusters~\cite{Antonini:2016gqe,Fra18_IMBH_LISA,Antonini:2018auk,Gerosa:2019zmo,Kri23_NSC},
the birthplaces of many metal-poor hosts such as Gaia BH3, so an analysis of larger samples should
add a component above the ceiling, as in GW analyses. Other properties of the binaries, such as
their period distribution, can help distinguish isolated from dynamical
formation~\cite{Nagarajan2025}; we leave this to future work.

\subsection{Binary evolution}\label{sec:disc-binary}

We evolved the BH progenitors as single stars, although every Gaia BH has a stellar companion.
Mass transfer or common-envelope evolution can strip the progenitor and lead to a lighter BH,
while accretion or a stellar merger can lead to a heavier one (e.g.,~\cite{Generozov:2023ppo}). Binary evolution could therefore
change the maximum BH mass at a given metallicity, which affects the reference population and the
comparison with stellar-evolution prescriptions. Single-star evolution is a closer approximation
for the dynamical channel of Ref.~\cite{DiCarlo2024}, in which about 80\% of the binaries form when
an existing BH captures a star and most do not undergo common-envelope evolution. For BHs from
isolated binaries, the comparison should use BH masses from binary population synthesis
(e.g.,~\cite{Belczynski2008,Giacobbo:2017qhh,COMPASTeam:2021tbl,Iorio:2022sgz,Fragos:2022jik,Chawla2022,Mapelli:2026ddy,Olejak:2026ign}).
Our model and reference population are motivated by \texttt{COSMIC} alone; in future work, we
plan to calibrate them to several population-synthesis codes, such as
\texttt{COMPAS}~\cite{COMPASTeam:2021tbl} and \texttt{POSYDON}~\cite{Fragos:2022jik}, since
different codes can give very different BH populations from the same initial
binaries~\cite{Guerrero:2026bap}.

\section{Conclusions}\label{sec:conclusions}

We have fitted a model of the BH mass distribution, in which the maximum BH mass rises toward low
metallicity up to a pair-instability limit, to the Gaia DR4 BHs, and forecast the constraints from
DR5 with mock catalogs. Our main conclusions are the following.

\begin{itemize}
\item The 19 DR4 BHs that we fit favor a mass function that flattens toward low metallicity
(Bayes factor about 14 against a constant power-law index), driven by the two heaviest BHs, BH3
and BH15, around metal-poor hosts. These hosts are far more common in DR4 than our host pool
predicts.
\item DR4 places the onset of pair instability above $36.5\,\Msun$ (95\%) but does not bound it
from above, and it constrains the maximum BH mass near solar metallicity only weakly.
\item With the 45 BHs expected in DR5, Gaia will measure the maximum BH mass at solar metallicity
to within $\pm2\,\Msun$ and its rise toward low metallicity to 20--30\%.
\item The heaviest DR4 BHs already exclude wind prescriptions that keep all BHs below
$30\,\Msun$. DR5 will be precise enough to distinguish winds weaker than those of
Ref.~\cite{Vink2001} from the standard rates, while the remnant-mass prescriptions remain indistinguishable. BH18, a
$17\,\Msun$ BH around a near-solar-metallicity star, lies above the reference maximum BH mass and
may point the other way.
\item If a fifth or more of the detected hosts are metal-poor, about 100 DR5 BHs can locate the
onset of pair instability to within about $\pm4\,\Msun$, comparable to current GW constraints, and
300 BHs to within a few \Msun\ if at least 10\% of the hosts are metal-poor.
\end{itemize}

The codes associated with this paper are publicly available, together with the data and scripts needed to reproduce all of its figures.\footnote{\url{https://github.com/saraghl/GaiaBH-max-mass.git}}

\acknowledgments

We thank Kareem El-Badry and Mathieu Renzo for useful comments.

D.W. gratefully acknowledges the Texas Advanced Computing Center (TACC) at The University of Texas at Austin for
providing computational resources under allocations PHY26026 and PHY26029, and the computing staff of the Institute
for Advanced Study for their support. D.W. acknowledges support in the form of complimentary academic subscriptions
from OpenAI (ChatGPT for Academic Researchers) and Anthropic (Claude for Scientists).

This work used large language models (LLMs), including Claude
Opus~5.5, Claude Fable~5.2, to assist with literature review,
running scripts, documentation, and refining parts of this text; all such use
was closely supervised by the authors.

This work has made use of data from the European Space Agency (ESA) mission \textit{Gaia}
(\url{https://www.cosmos.esa.int/gaia}), processed by the \textit{Gaia} Data Processing and Analysis Consortium
(DPAC, \url{https://www.cosmos.esa.int/web/gaia/dpac/consortium}). Funding for the DPAC has been provided by national
institutions, in particular the institutions participating in the \textit{Gaia} Multilateral Agreement.

\appendix

\section{Calibration of the population model to \texttt{COSMIC}}\label{app:calibration}

\begin{figure*}[t]
\centering
\includegraphics[width=\linewidth]{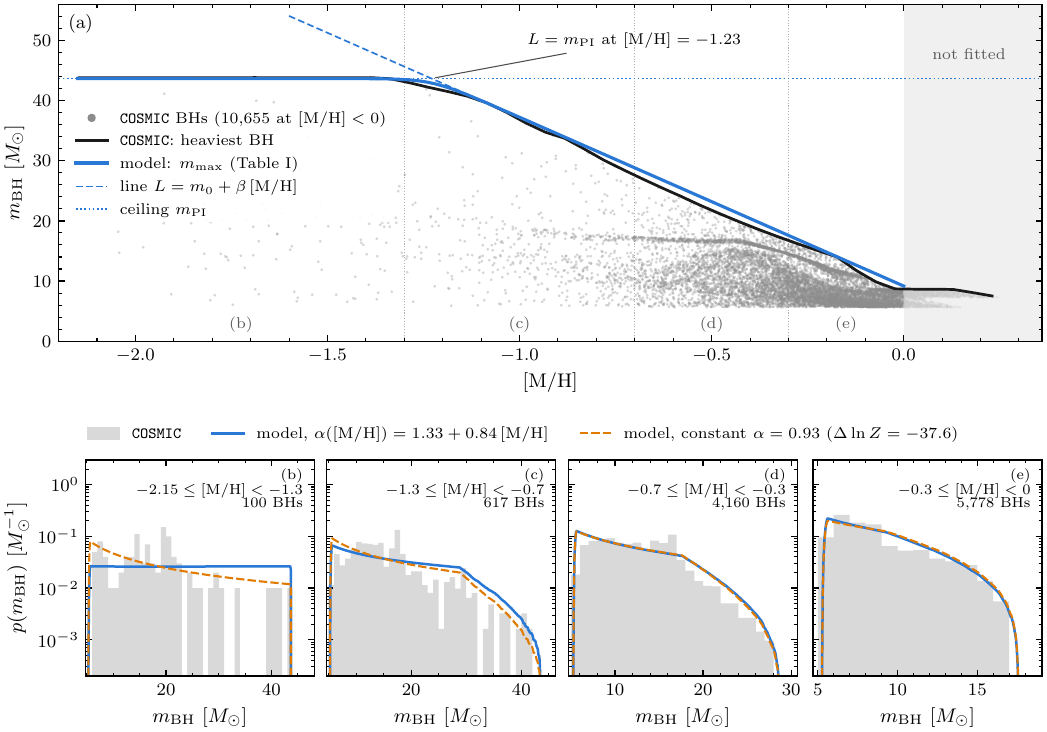}
\caption{Calibration of our reference model to the single-star BHs of our \texttt{COSMIC} simulation.
(a) We show the simulated BHs (grey points), the heaviest BH on the prescription grid of
Appendix~\ref{app:cosmic} (black), and the maximum BH mass of our reference model (blue), which
joins the line $L$ (dashed) to the ceiling $\mpi$ (dotted). The model follows the heaviest
simulated BH to within $1.5\,\Msun$ at all $\feh < 0$. (b)--(e) Similar comparison for the mass
distributions in four metallicity bins, for our reference model with
$\alpha(\feh) = \alpha + \alpha_1\feh$ (blue) and the best fit with a constant index (orange
dashed). Note that the fit is dominated by the metal-rich BHs, which are the most numerous.}
\label{fig:calibration}
\end{figure*}

Figure~\ref{fig:calibration} compares the reference model of Table~\ref{tab:truth} with the BHs
of our \texttt{COSMIC} simulation (Sec.~\ref{sec:popsynth}). In panel (a), the heaviest BH falls
nearly linearly with metallicity for $-1.2 \lesssim \feh \le 0$ and is flat at the
pair-instability limit below $\feh \approx -1.4$. The line and the ceiling of
Eqs.~\eqref{eq:edge} and~\eqref{eq:line} follow both regimes: the maximum BH mass of the model lies
within $1.5\,\Msun$ of the heaviest simulated BH at all $\feh < 0$.

Panels (b)--(e) compare the mass functions. Near solar metallicity, where most of the BHs form,
both models describe the simulated BHs; $\alpha(\feh)$ gives fewer BHs above $10\,\Msun$ at
$-0.3 \le \feh < 0$ (29\% against 31\% for a constant index, and 22\% in the simulation), and this
metal-rich range drives the preference for $\alpha_1 > 0$, by $\Delta \ln Z = 37.6$. Below
$\feh = -0.7$, which contains only 7\% of the simulated BHs, the linear $\alpha(\feh)$ makes the
mass function too flat: 49\% of the model BHs at $\feh < -1.3$ lie above $25\,\Msun$, against
11\% in the simulation (28\% for a constant index). Our mock catalogs therefore contain more heavy metal-poor BHs than the single stars of
\texttt{COSMIC}, but fewer than the DR4 BHs prefer, which favor a stronger flattening toward low
metallicity ($\alpha_1 \approx 3$, against 0.84; Sec.~\ref{sec:dr4}). The forecasts for $\mpi$
therefore lie between these two cases.

\section{Maximum BH mass under other \texttt{COSMIC} prescriptions}\label{app:cosmic}

Table~\ref{tab:settings} lists the \texttt{COSMIC} prescriptions that we compare with Gaia in
Sec.~\ref{sec:physics}, together with the maximum BH mass that each predicts at three metallicities. Each
changes one setting from the reference model of Sec.~\ref{sec:popsynth}, and the maximum BH mass is
computed on the grid of initial masses and metallicities described there. For the stochastic
prescription of Ref.~\cite{MandelMuller2020} (\texttt{remnantflag}~$=5$), we use the accompanying
settings recommended in the \texttt{COSMIC} documentation.

We exclude four options that \texttt{COSMIC} provides. The remnant prescription of
Ref.~\cite{Hurley2000} (\texttt{remnantflag}~$=0$) forms no BHs above $\feh \approx -0.6$, in
contrast with the BHs of about $9\,\Msun$ that Gaia has found around stars of near-solar
metallicity~\cite{ElBadry2023BH1,ElBadry2023BH2}. Switching off winds entirely
(\texttt{windflag}~$=-1$) is not a physical model. Reducing the metallicity dependence of the
winds of stars close to the Eddington limit (\texttt{eddlimflag}~$=1$) changes the maximum BH
mass by at most $1\,\Msun$. We also exclude the weak pulsational pair instability
(\texttt{pisn}~$=-5$), which the \texttt{COSMIC} documentation does not tie to a published model.

\begin{table*}
\caption{Maximum BH mass $\mmax$ predicted by \texttt{COSMIC} at three metallicities. The first
row is our baseline (Sec.~\ref{sec:popsynth}). Each other row changes one prescription from the
baseline. The last column gives the \texttt{COSMIC} setting.}
\label{tab:settings}
\begin{ruledtabular}
\begin{tabular}{lrrrl}
 & \multicolumn{3}{c}{$\mmax\,[\Msun]$} & \\
\cline{2-4}
Prescription & $\feh = 0$ & $\feh = -1$ & $\feh = -2$ & Setting \\
\colrule
Baseline & 8.7 & 36.9 & 43.8 & \\
\colrule
\multicolumn{5}{l}{\textit{Winds}} \\
Ref.~\cite{Hurley2000} & 16.5 & 26.2 & 28.3 & \texttt{windflag}~$=0$ \\
Ref.~\cite{Belczynski2008} & 8.7 & 18.7 & 24.2 & \texttt{windflag}~$=1$ \\
Ref.~\cite{Vink2001}, without luminous blue variables & 9.0 & 42.4 & 43.8 & \texttt{windflag}~$=2$ \\
Baseline winds reduced by a factor of 3 & 18.0 & 43.8 & 43.8 & \texttt{windflag}~$=5$ \\
Ref.~\cite{Bjorklund2023} & 27.8 & 43.8 & 43.8 & \texttt{windflag}~$=6$ \\
Ref.~\cite{Krticka2024} & 28.0 & 43.8 & 43.8 & \texttt{windflag}~$=7$ \\
\colrule
\multicolumn{5}{l}{\textit{Remnant mass}} \\
Ref.~\cite{Belczynski2002} & 11.4 & 37.4 & 44.3 & \texttt{remnantflag}~$=1$ \\
Ref.~\cite{Belczynski2008} & 10.9 & 36.9 & 43.8 & \texttt{remnantflag}~$=2$ \\
Delayed, Ref.~\cite{Fryer2012} & 8.0 & 36.9 & 43.8 & \texttt{remnantflag}~$=4$ \\
Stochastic, Ref.~\cite{MandelMuller2020} & 11.3 & 37.3 & 44.2 & \texttt{remnantflag}~$=5$ \\
Explodability criteria, Ref.~\cite{Maltsev2025} & 10.3 & 36.9 & 43.8 & \texttt{remnantflag}~$=6$ \\
Ref.~\cite{Fryer2022} & 10.9 & 36.9 & 43.8 & \texttt{remnantflag}~$=7$ \\
\colrule
\multicolumn{5}{l}{\textit{Pair instability}} \\
No pulsational pair instability & 8.7 & 37.0 & 59.7 & \texttt{pisn}~$=0$ \\
Ref.~\cite{SperaMapelli2017} & 8.2 & 35.1 & 45.4 & \texttt{pisn}~$=-1$ \\
Fit to the models of Ref.~\cite{Woosley2019} & 8.7 & 36.3 & 44.6 & \texttt{pisn}~$=-3$ \\
Ref.~\cite{Renzo2022}, parameters of Ref.~\cite{Hendriks2023} & 8.7 & 37.0 & 55.3 & \texttt{pisn}~$=-4$ \\
\end{tabular}
\end{ruledtabular}
\end{table*}

\section{Hierarchical likelihood with selection effects}\label{app:inference}

\begin{figure*}[t]
\centering
\includegraphics[width=\textwidth]{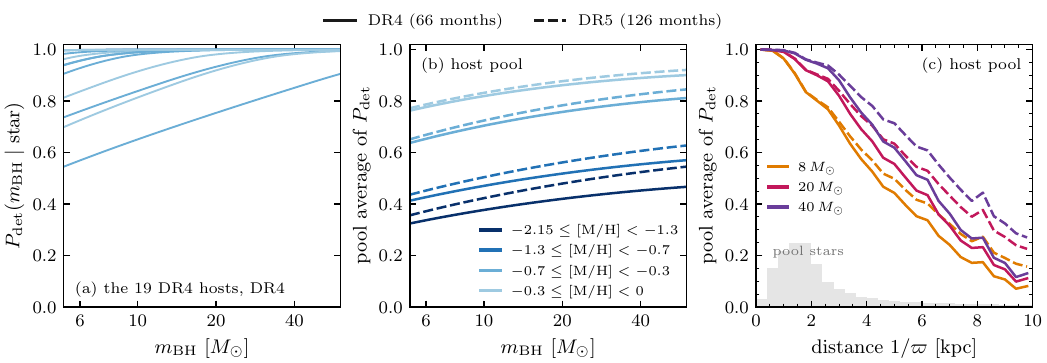}
\caption{Detection probability $\Pdet(m \mid \mathrm{star})$ [Eq.~\eqref{eq:pdet}], i.e., the fraction of
orbits that pass our cuts. (a) We show $\Pdet$ in DR4 for each of the 19 DR4 hosts that we fit.
(b) $\Pdet$ averaged over the stars of our host pool in four metallicity bins, for DR4 (solid) and
DR5 (dashed). (c) The pool average as a function of distance $1/\varpi$, for BHs of 8, 20 and
$40\,\Msun$; the grey histogram shows the distances of the pool stars. For the nearby and bright
DR4 hosts, $\Pdet$ is high and depends only weakly on the BH mass. Over the pool, however, $\Pdet$
falls with distance, and is therefore lowest for the metal-poor stars, which lie mostly in the
distant halo. Note that the longer baseline of DR5 mainly helps distant stars and heavy BHs.}
\label{fig:selection}
\end{figure*}

\subsection{Derivation of the likelihood}\label{app:like}

We derive Eq.~\eqref{eq:like} from Eq.~(10) of Ref.~\cite{Mandel2019}. Each system is described by
$\theta = (m, s, o)$. Here $m$ is the BH mass and $s$ labels the companion star in the pool, with
$s = 1, \dots, N_\star$. The companion star fixes the metallicity $\feh_s$, the parallax and its
uncertainty, the magnitude $G_s$ and the stellar mass $M_{\star,s}$. The orbit is
$o = (P, e, i, \omega)$.

In our population model, each star of the pool has the same probability $1/N_\star$ of hosting
the BH. The orbit follows the distribution $p(o) = p(P)\,p(e)\,p(\cos i)\,p(\omega)$ of
Sec.~\ref{sec:selection}. The BH mass follows Eq.~\eqref{eq:pop} at the metallicity of the companion
star. The population distribution is therefore
\begin{equation}
p_\mathrm{pop}(\theta \mid \Lambda) = \frac{1}{N_\star}\,p(o)\,p(m \mid \feh_s, \Lambda).
\label{eq:app-pop}
\end{equation}
Only the last factor depends on $\Lambda$.

For each detected system $i$, we take its companion star $s_i$ and its orbit $o_i$ as known. Its
mass is represented by $K$ samples $m_{ik}$ of the mass posterior, drawn under the prior
$\pi(m) \propto 1/m$. With these variables, Eq.~(10) of Ref.~\cite{Mandel2019} reads
\begin{equation}
p(\Lambda \mid \{d_i\}) \propto \pi(\Lambda) \prod_{i=1}^{N} \frac{\mathcal{N}_i(\Lambda)}{\mathcal{D}(\Lambda)},
\label{eq:app-mandel}
\end{equation}
where $\{d_i\}$ are the data of the $N$ detected systems and $\pi(\Lambda)$ is the prior of
Table~\ref{tab:priors}. The numerator and denominator are
\begin{align}
\mathcal{N}_i(\Lambda) &= \frac{1}{K}\sum_{k=1}^{K}\frac{p_\mathrm{pop}(m_{ik}, s_i, o_i \mid \Lambda)}{\pi(m_{ik})},
\label{eq:app-num}\\
\mathcal{D}(\Lambda) &= \int p_\mathrm{det}(\theta)\,p_\mathrm{pop}(\theta \mid \Lambda)\,d\theta .
\label{eq:app-den}
\end{align}
The selection function $p_\mathrm{det}(\theta)$ equals one if a system with parameters $\theta$
passes our cuts and zero otherwise.

\paragraph*{Numerator.} Substituting Eq.~\eqref{eq:app-pop} into Eq.~\eqref{eq:app-num} gives
\begin{equation}
\mathcal{N}_i(\Lambda) = \frac{p(o_i)}{N_\star}\,\frac{1}{K}\sum_{k=1}^{K}\frac{p(m_{ik} \mid \feh_i, \Lambda)}{\pi(m_{ik})},
\end{equation}
where $\feh_i$ is the metallicity of the companion star $s_i$. The prefactor $p(o_i)/N_\star$ is
the same for every $\Lambda$. It does not change the posterior, and we drop it. The selection
function does not appear in $\mathcal{N}_i$ because every system in the catalog has passed the
cuts~\cite[Eqs.~(5)--(7)]{Mandel2019}.

\paragraph*{Denominator.} The integral over $\theta$ consists of a sum over the $N_\star$ stars
of the pool and integrals over $m$ and $o$. Substituting Eq.~\eqref{eq:app-pop} into
Eq.~\eqref{eq:app-den} gives
\begin{multline}
\mathcal{D}(\Lambda) = \frac{1}{N_\star}\sum_{s=1}^{N_\star}\int p(m \mid \feh_s, \Lambda) \\
\times \left[\int p(o)\,p_\mathrm{det}(m, s, o)\,do\right] dm .
\end{multline}
The term in brackets is the fraction of orbits that pass the cuts for a BH of mass $m$ around
star $s$. This is the detection probability $\Pdet(m \mid \mathrm{star}\ s)$ of
Eq.~\eqref{eq:pdet} below. The denominator is therefore the detectable fraction
$\varepsilon(\Lambda)$ of Eq.~\eqref{eq:eps}.

\paragraph*{Result.} Each of the $N$ factors in Eq.~\eqref{eq:app-mandel} is the sample average
of $p(m_{ik} \mid \feh_i, \Lambda)/\pi(m_{ik})$ divided by $\varepsilon(\Lambda)$. Dropping the
constant prefactors, the posterior is $p(\Lambda \mid \{d_i\}) \propto \pi(\Lambda)\,\mathcal{L}(\Lambda)$
with the likelihood of Eq.~\eqref{eq:like}. Reference~\cite{Yamaguchi2026} also fits the total
number of systems in the population. Marginalizing over this number with a prior inversely
proportional to it gives the same posterior for $\Lambda$~\cite[Eqs.~(13)--(14)]{Mandel2019}.

\paragraph*{Conditioning on the hosts.} For DR4, we do not assume that every star of the pool is
equally likely to host a BH. We instead treat the host of each detected BH as given and model only
its mass. The population distribution of the mass given host $s$ is $p(m \mid \feh_s, \Lambda)$,
and the selection depends on $\Lambda$ only through the probability that a BH of this mass around
this host is detected. Applying Eq.~(10) of Ref.~\cite{Mandel2019} to each BH separately then gives
a numerator as above and a denominator
$\int p(m \mid \feh_i, \Lambda)\,\Pdet(m \mid \mathrm{star}\ i)\,dm$ for each BH, which is
Eq.~\eqref{eq:like-host}.

\paragraph*{Numerical settings.} Table~\ref{tab:numerics} lists the numerical settings. To
evaluate $\varepsilon(\Lambda)$, we group the stars of the pool into bins of metallicity, sum
$\Pdet$ over the stars of each bin once before the sampling, and compute the mass integral on a
grid that ends at the maximum BH mass of each bin. We compute $\Pdet$ on a grid of BH masses and
interpolate it in $\ln m$.

\begin{table}[b]
\caption{Numerical settings of the inference.}
\label{tab:numerics}
\begin{ruledtabular}
\begin{tabular}{ll}
Setting & Value \\
\colrule
Mass samples per BH & 500 \\
Metallicity bins for $\varepsilon$ & 0.05~dex \\
BH masses for $\Pdet$ & 80, from 5 to $300\,\Msun$ \\
Orbital geometries $f$ for $\Pdet$ & 40 \\
Mass-integral points & 64, uniform in $\ln m$ \\
Live points & 500 \\
Sampling method & Random slice sampling \\
Stopping criterion & $\Delta \ln Z < 0.1$ \\
\end{tabular}
\end{ruledtabular}
\end{table}

\subsection{Detection probability}\label{app:pdet}

\paragraph*{Detection cuts.} By Kepler's third law, the angular semi-major axis of the orbit of
the star around the center of mass is~\cite{Lam2025}
\begin{equation}
a_0 = \varpi\,\frac{m}{(m + M_\star)^{2/3}}\left(\frac{P}{\mathrm{yr}}\right)^{2/3},
\label{eq:a0}
\end{equation}
with masses in \Msun. We require $a_0/\sigma_{a_0} > 5$ and, for the DR5 forecast,
$\varpi/\sigma_\varpi > 5$~\cite{Nagarajan2025}, with
uncertainties~\cite{Lam2025}
\begin{equation}
\sigma_\varpi = \sigma_{a_0} = \frac{0.48\,\sigma_\mathrm{AL}(G)}{\sqrt{N_\mathrm{vis}}},
\label{eq:sigma}
\end{equation}
where $N_\mathrm{vis}$ is the number of visibility periods and $\sigma_\mathrm{AL}(G)$ the
along-scan uncertainty of a single measurement for a star of magnitude $G$. Since $N_\mathrm{vis}$
grows in proportion to the observing time $T$, we scale the DR3 parallax uncertainty of each star
by $(34~\mathrm{months}/T)^{1/2}$. For the DR4 hosts, we use the parallax uncertainties of the
DR4 orbital solutions~\cite{GaiaDR4BH}, scaled in the same way. These differ from the median for
single stars of the same $G$ by factors of 0.7--2.1, but replacing them by that median leaves our
DR4 fit unchanged: every host passes the parallax cut either way, and for every host the RUWE cut
below, which depends on $\sigma_\mathrm{AL}(G)$ alone, is stricter than the $a_0$ cut. A source is passed on to the orbital models if its RUWE exceeds
1.4~\cite{Halbwachs2023,Lam2025}. The RUWE is related to the excess astrometric noise
$\delta\theta$ by $\delta\theta \approx \sigma_\mathrm{AL}(G)\,\sqrt{\mathrm{RUWE}^2 -
1}$~\cite{Belokurov2020,Lam2025}, so the cut requires $\delta\theta > 0.98\,\sigma_\mathrm{AL}(G)$,
with $\sigma_\mathrm{AL}(G)$ from Ref.~\cite{Holl2023} as tabulated in
\texttt{gaiamock}~\cite{ElBadry2024}. For an orbit sampled many times,
$\delta\theta = a_0\sqrt{f(i, e, \omega)}$~\cite{Penoyre2020,Lam2025}, with
\begin{equation}
f(i, e, \omega) = 1 - \frac{\sin^2 i}{2} - \frac{3 + \sin^2 i\,(\cos^2\omega - 2)}{4}\,e^2 ,
\label{eq:f}
\end{equation}
which equals 1 for a circular face-on orbit and 1/2 for a circular edge-on orbit. We apply the
cuts to the expected signals, without measurement noise. Since $a_0$ grows with the period, each
cut is passed above a minimum period. Writing $a_0 = \varpi\,c\,(P/\mathrm{yr})^{2/3}$ with
$c = m/(m + M_\star)^{2/3}$,
\begin{align}
P_{a_0} &= \left(\frac{5\,\sigma_{a_0}}{\varpi\,c}\right)^{3/2}~\mathrm{yr}, \label{eq:pa0}\\
P_\mathrm{RUWE}(f) &= \left(\frac{0.98\,\sigma_\mathrm{AL}}{\varpi\,c}\right)^{3/2}
f^{-3/4}~\mathrm{yr}. \label{eq:pruwe}
\end{align}
For long periods, the observations cover only part of the orbit and the single-star model absorbs
part of the orbital motion~\cite{Lam2025}. We nevertheless keep periods up to $P_\mathrm{cap} =
4400$~days in both DR4 and DR5, since 5 of the 26 DR4 BHs have periods above 2000~days, up to
4400~days for Gaia BH3~\cite{GaiaDR4BH}. For periods longer than the observing time $T$, the
expression $\delta\theta = a_0\sqrt{f}$ therefore overestimates the excess noise, and with it
the detection probability. Over the pool, periods above $T \approx 2000$~days provide 26\% of
$\Pdet$ for a $6\,\Msun$ BH and 22\% for a $40\,\Msun$ BH in DR4, since light BHs pass the RUWE
cut only at longer periods. The overestimate thus makes light BHs appear more detectable than
heavy ones, which biases the inferred $\alpha$ low, toward a flatter mass function. For the 19 DR4
hosts, the share is 21--22\% at every mass, so the effect on our DR4 fit is small, and in DR5,
with $T \approx 3800$~days, these periods provide only 4\% of $\Pdet$. The mock catalogs are
drawn with the same approximation, so it does not bias the forecasts themselves.

\paragraph*{DR4 search cuts.} For the DR4 fit, we use the cuts of the DR4 BH
search~\cite{GaiaDR4BH}: $\varpi/\sigma_\varpi > 7$ in place of $\varpi/\sigma_\varpi > 5$, an astrometric mass function
$m^3/(m + M_\star)^2$ above $2\,\Msun$, and a companion mass above twice that of the host. With
$M_\star \le 1.42\,\Msun$ for the DR4 hosts and $m > \mmin = 5.2\,\Msun$, the last two are always
met, and the parallax cut, which all 19 hosts pass, does not depend on $m$. Each factor of
Eq.~\eqref{eq:like-host} is therefore unchanged, and the DR4 fit is identical to one with the
cuts of Ref.~\cite{Nagarajan2025}. Over the pool, the parallax cut removes 4--6\% of the detectable systems, almost
independently of the BH mass, so it would lower the number of DR5 BHs slightly without changing
the forecast precision at fixed $N$.

\paragraph*{DR3 cuts.} We also fit DR4 with the DR3 acceptance cuts~\cite{Halbwachs2023,Lam2025},
which replace the parallax cut by $\varpi/\sigma_\varpi > 20{,}000~\mathrm{days}/P$, removing short
periods, and require $a_0/\sigma_{a_0} > \max[5,\,158\,(P/\mathrm{day})^{-1/2}]$. They do not
change the inferred parameters beyond the sampling noise (Sec.~\ref{sec:dr4-results}).

The detection probability $\Pdet(m \mid \mathrm{star})$ is the probability that a BH of mass $m$
around a given star would pass these cuts, averaged over all orbits. If the star fails the
parallax cut, $\Pdet = 0$ for every $m$.

\paragraph*{Minimum period.} We first fix the eccentricity and the orientation of the orbit. The
$a_0$ cut is then passed by all periods longer than $P_{a_0}$ [Eq.~\eqref{eq:pa0}], and the RUWE
cut by all periods longer than $P_\mathrm{RUWE}(f)$ [Eq.~\eqref{eq:pruwe}]. The RUWE limit
depends on the eccentricity and orientation only through the factor $f$ of Eq.~\eqref{eq:f}. For
a circular orbit seen face-on, $f = 1$. For a circular orbit seen edge-on, $f = 1/2$, and the
RUWE cut requires a period longer by a factor $2^{3/4} \approx 1.7$. An orbit passes both cuts if
its period is longer than
\begin{equation}
P_\mathrm{lim}(f) = \max\left[P_{a_0},\,P_\mathrm{RUWE}(f)\right].
\end{equation}

\paragraph*{Fraction of periods.} A detected orbit must also have a period below the limit
$P_\mathrm{cap}$ of the release. Since we draw $\ln P$ uniformly between $\ln(100~\mathrm{d})$
and $\ln(4400~\mathrm{d})$, the probability that the period lies between two values $P_1$ and
$P_2$ is $\ln(P_2/P_1)/\ln 44$. The fraction of periods that pass the cuts is therefore
\begin{equation}
F(f) = \frac{\ln\!\left\{P_\mathrm{cap} / \max[P_\mathrm{lim}(f),\,100~\mathrm{d}]\right\}}{\ln 44}.
\end{equation}
The maximum covers the case in which every drawn period passes the cuts. When
$P_\mathrm{lim}(f) > P_\mathrm{cap}$, no period passes and $F = 0$.

\paragraph*{Average over orientations.} Each eccentricity and orientation gives its own value of
$f$. Our distributions of $e$, $\cos i$ and $\omega$ therefore define a distribution $p(f)$, and
the detection probability is the average of $F$ over it,
\begin{equation}
\Pdet(m \mid \mathrm{star}) = \int F(f)\,p(f)\,df.
\label{eq:pdet}
\end{equation}
In practice, we divide the distribution of $f$ into 40 intervals that each contain the same
fraction of orbits. We evaluate $F$ at one value of $f$ per interval and take the mean.

Figure~\ref{fig:selection} shows the result. For the 19 DR4 hosts, which are nearby and bright,
$\Pdet$ lies between 0.57 and 1 for a $6\,\Msun$ BH and above 0.85 for a $40\,\Msun$ BH, so the
per-star normalization of Eq.~\eqref{eq:like-host} varies little with mass. Over the pool,
$\Pdet$ falls with distance, because both the parallax and $a_0$ scale as $1/d$, and it rises
slowly with the BH mass. Metal-poor stars of the pool, mostly in the halo, lie farther away, with a median distance of
8.1~kpc below $\feh = -1.3$ against 1.6~kpc above $\feh = -0.3$, so their $\Pdet$ is lower:
0.34 against 0.78 for a $6\,\Msun$ BH in DR4. In DR4, 13\% of the pool stars fail the parallax cut, and in DR5 9\%.
The longer baseline of DR5 raises $\Pdet$ mostly for distant stars and heavy BHs, since the RUWE
cut, which does not depend on the baseline, sets the limit for most systems.

\begin{table}[!t]
\caption{The Gaia DR4 BHs~\cite{GaiaDR4BH}: orbital period $P$, type of the luminous companion,
metallicity of the companion, BH mass $m_\mathrm{BH}$, and whether the BH enters our fit (SB1:
spectroscopic orbit; sdB: hot subdwarf; WD: white dwarf).
Metallicities are the XGBoost values of Ref.~\cite{Andrae2023}, except for those marked $a$, which
are taken from Ref.~\cite{GaiaDR4BH}. No metallicity is given for the hot subdwarf and white
dwarf companions, for which XP metallicities are not meaningful.}
\label{tab:dr4-sample}
\begin{ruledtabular}
\begin{tabular}{lrlrrl}
Name & $P$ [d] & Companion & $\feh$ & $m_\mathrm{BH}\,[\Msun]$ & Status \\
\colrule
BH1 & 185.4 & star & $-0.14$ & 8.7 & fitted \\
BH2 & 1276.9 & star & $-0.23$ & 8.9 & fitted \\
BH3 & 4399.6 & star & $-1.82$ & 31.1 & fitted \\
BH4 & 1.9 & star & $-0.33$ & 8.9 & SB1 orbit \\
BH5 & 1174.0 & star & $-0.42$ & 12.8 & fitted \\
BH6 & 2951.0 & sdB & --- & 9.8 & sdB host \\
BH7 & 1821.0 & star & $-0.67$ & 14.3 & fitted \\
BH8 & 1828.0 & star & $+0.07$ & 11.0 & $\feh > 0$ \\
BH9 & 1333.3 & star & $-0.52$ & 10.2 & fitted \\
BH10 & 1820.0 & sdB & --- & 8.9 & sdB host \\
BH11 & 164.1 & star & $-0.12$ & 7.9 & fitted \\
BH12 & 1790.3 & star & $-0.16$ & 9.4 & fitted \\
BH13 & 1147.0 & star & $-0.29$ & 6.0 & fitted \\
BH14 & 1237.0 & star & $+0.32^a$ & 9.7 & $\feh > 0$ \\
BH15 & 2620.7 & star & $-1.22$ & 37.4 & fitted \\
BH16 & 925.5 & star & $-0.30$ & 7.6 & fitted \\
BH17 & 21.7 & star & $-0.01^a$ & 7.8 & $P < 100$~d \\
BH18 & 1902.0 & star & $-0.11$ & 17.2 & fitted \\
BH19 & 622.0 & star & $-0.13$ & 7.0 & fitted \\
BH20 & 586.0 & star & $-0.39$ & 7.8 & fitted \\
BH21 & 172.8 & WD & --- & 10.2 & WD host \\
BH22 & 104.2 & star & $-0.16$ & 12.1 & fitted \\
BH23 & 2144.0 & star & $-0.10$ & 7.5 & fitted \\
BH24 & 2117.0 & star & $-0.42$ & 9.2 & fitted \\
BH25 & 1397.0 & star & $-0.47$ & 7.4 & fitted \\
BH26 & 1984.4 & star & $-0.06$ & 8.1 & fitted \\
\end{tabular}
\end{ruledtabular}
\end{table}

\section{Gaia DR4 black holes used in the analysis}\label{app:dr4-sample}
Table~\ref{tab:dr4-sample} lists the 26 BHs of Gaia DR4~\cite{GaiaDR4BH} and states which of them
enter the analysis of Sec.~\ref{sec:dr4}. We fit 19 of them. The other seven fall outside the
population or the selection that we model:
\begin{itemize}
\item BH6 and BH10 orbit hot subdwarfs (sdB) and BH21 orbits a white dwarf. These companions have
lost their envelopes and are not part of the DR3 companion pool from which we build the selection
(Sec.~\ref{sec:selection}). Their binaries have also gone through mass transfer, which our
single-star population model does not describe.
\item BH4 has a spectroscopic orbit with a period of 1.9~days, and BH17 an astrometric orbit with
a period of 22~days. Our selection is defined for astrometric orbits with periods of 100 to
4400~days (Sec.~\ref{sec:selection}).
\item BH8 and BH14 have companions above solar metallicity. Above $\feh = 0$ the maximum BH mass
of \texttt{COSMIC} stops falling and stays near $9\,\Msun$, which the model of
Sec.~\ref{sec:model} does not describe. We therefore restrict both the calibration to
\texttt{COSMIC} and the fits to $\feh \le 0$.
\end{itemize}
The excluded BHs have masses of 8 to $11\,\Msun$, so removing them does not change the heaviest
BHs of the sample.


\bibliography{refs}

\end{document}